\documentclass[a4paper,11pt]{article}
\pdfoutput=1 

\usepackage{jcappub} 

\usepackage[T1]{fontenc} 
\usepackage{epstopdf}  
\usepackage{orcidlink}

\title{\boldmath The Fate of the Universe in Quintom Cosmology in Light of DESI DR2}

\author[a,b]{Xin Ren\orcidlink{0000-0002-5450-0209},} \emailAdd{rx@lzu.edu.cn}

\author[c,d]{Yi-Fu~Cai\orcidlink{0000-0003-0706-8465},} \emailAdd{yifucai@ustc.edu.cn}
 
\author[e]{Si-Yu Li\orcidlink{0000-0001-5979-8633},}\emailAdd{lisy@ihep.ac.cn}

\author[e]{Yang Liu\orcidlink{0009-0005-6637-3031},}\emailAdd{liuy92@ihep.ac.cn}

\author[f,g]{Xinmin Zhang\orcidlink{0000-0002-1731-3383}} \emailAdd{xmzhang@ihep.ac.cn}

\affiliation[a]{Lanzhou Center for Theoretical Physics, Key Laboratory of Theoretical
Physics of Gansu Province, and Key Laboratory of Quantum Theory and Applications of
MoE, Lanzhou University, Lanzhou 730000, China}
\affiliation[b]{Institute of Theoretical Physics \& Research Center of Gravitation,
School of Physical Science and Technology, Lanzhou University, Lanzhou 730000, China}
\affiliation[c]{Department of Astronomy, School of Physical Sciences, University of Science and Technology of China, Hefei 230026, China}
\affiliation[d]{CAS Key Laboratory for Research in Galaxies and Cosmology, School of Astronomy and Space Science, University of Science and Technology of China, Hefei 230026, China}
\affiliation[e]{Key Laboratory of Particle Astrophysics, Institute of High Energy Physics, Chinese Academy of Sciences, Beijing 100049, China}
\affiliation[f]{Theoretical Physics Division, Institute of High Energy Physics, Chinese Academy of Sciences, 19B Yuquan Road, Shijingshan District, Beijing 100049, China}
\affiliation[g]{School of Nuclear Science and Technology, University of Chinese Academy of Sciences, Beijing 101408, China}

\abstract{We investigate the future fate of the Universe in Quintom dark energy scenarios. We first summarize the possible future fates of the Universe corresponding to different parametrized dark energy models.  In particular, the Dark Energy Spectroscopic Instrument DR2 constraints favoring a Quintom-B evolution suggest a future transition from accelerated to decelerated expansion under the Chevallier--Polarski--Linder (CPL) extrapolation. We then consider a two-field oscillating Quintom model in which the effective dark energy EoS repeatedly crosses the cosmological constant boundary.  By relating the model parameters to the observationally constrained CPL parameters, we investigate its future cosmological evolution. The oscillating Quintom scenario exhibits alternating phases of cosmic expansion and contraction, demonstrating that this scenario can produce a richer evolutionary behavior for the Universe.  }

\begin{document}

\maketitle
\flushbottom

\section{Introduction}
\label{sec:introduction}

The discovery of the accelerated expansion of the Universe established
dark energy as a central component of modern cosmology~\cite{SupernovaSearchTeam:1998fmf, SupernovaCosmologyProject:1998vns}. In the standard
$\Lambda$CDM model, dark energy is identified with the cosmological
constant, which has a constant energy density and an equation of state
(EoS) parameter of $w_{\mathrm{de}}=-1$. However, the cosmological constant is not the
only possible explanation for cosmic acceleration. Dynamical dark energy
allows the EoS parameter to depart from $-1$ and evolve with time,
leading to a richer range of cosmological dynamics~\cite{Copeland:2006wr,Zhao:2017cud}.

Depending on the value of $w_{\mathrm{de}}$, dark energy is conventionally classified as quintessence dark energy~\cite{Ratra:1987rm, Caldwell:1997ii} for $w_{\mathrm{de}}>-1$ and phantom dark energy~\cite{Caldwell:1999ew,Caldwell:2003vq} for $w_{\mathrm{de}}<-1$. Models in which $w_{\mathrm{de}}$
crosses the cosmological constant boundary are known as Quintom dark energy~\cite{Feng:2004ad,Cai:2009zp}.
A transition from quintessence to phantom behavior is commonly referred to as Quintom-A as redshift decreases, while those evolving from the phantom regime to the quintessence regime are classified as Quintom-B~\cite{Xia:2005ge,Guo:2006pc,Cai:2025mas}.
More general scenarios allow repeated crossings of $w_{\mathrm{de}}=-1$, such as oscillating Quintom models~\cite{Feng:2004ff}.  Oscillating Quintom models can be constructed and studied through phenomenological parametrizations~\cite{Xia:2004rw,Zhao:2005vj,Nojiri:2006ww,Li:2011dr} and can also be realized in physical models such as multi-field theories and modified gravity theories~\cite{Xiong:2007cn,Xiong:2008ic,Bamba:2009kc,Cai:2010zma}. These scenarios are often associated with bounce cosmology~\cite{Cai:2007qw,Cai:2011tc,Qiu:2025oop,Zhang:2026cux} and cyclic universe~\cite{Steinhardt:2002ih,Piao:2004me,Brown:2004cs}.
Over the more than two decades since the concept of Quintom dark energy was proposed, many types of physical models have been developed to realize this scenario, such as multi-field models, higher-derivative scalar field models, modified gravity models, interacting dark energy models~\cite{Ren:2026jyw,Guo:2004fq,Wei:2005nw,Cai:2005ie,Zhang:2005eg,Zhang:2005kj,Wu:2005apa,Li:2005fm,Zhao:2006mp,Sadeghi:2008qp,Saridakis:2009jq,Nojiri:2006ri,Nojiri:2017ncd}.

Although the $\Lambda$CDM model has achieved remarkable success, the recent observational analyses that explore possible deviations from $\Lambda$CDM have motivated renewed interest in dynamical dark energy~\cite{CosmoVerseNetwork:2025alb,DiValentino:2021izs,Abdalla:2022yfr,Cai:2026swf}. In particular, recent analyses by the Dark Energy Spectroscopic Instrument (DESI), combined with supernova and cosmic microwave background data, have indicated a preference for dynamical dark energy with $w$ crossing $-1$, which is called Quintom behavior or Phantom crossing~\cite{DESI:2024mwx,DESI:2025zgx,DESI:2024aqx,DESI:2024kob,DESI:2025wyn}. The Dark Energy Survey (DES) collaboration also constrains the Chevallier--Polarski--Linder (CPL) parameters~\cite{Chevallier:2000qy, Linder:2002et} with its full six-year data set, which is consistent with DESI results~\citep{DES:2026jmi}. These results have stimulated extensive investigations on dark energy theory with $w$ crossing $-1$~\cite{Yang:2024kdo,Li:2026asg,RoyChoudhury:2025dhe,Odintsov:2024woi,Wolf:2024stt,Wolf:2025jlc,Yang:2025kgc,Yang:2025mws,Gomez-Valent:2025mfl,Efstratiou:2025iqi,Scherer:2025esj,Li:2025eqh,Ling:2025lmw,Giare:2024gpk,Ye:2024ywg,Reboucas:2024smm,Gialamas:2025pwv,Pang:2025lvh,Li:2025ops,Goh:2025upc,Goh:2026puj,Thanankullaphong:2026anl,Addazi:2026ulq,Wang:2026hjy,Zhang:2026axl,Montani:2026bzk,Koutroulis:2026gjr}.

Beyond explaining the present acceleration, the nature of dark energy also affects the long-term fate of the Universe. A cosmological constant leads to asymptotically de Sitter expansion, whereas dynamical dark energy can allow different futures, including a Big Rip, a return to decelerated expansion, even contracting or more complex evolution involving repeated transitions between different dynamical regimes~\cite{deHaro:2023lbq}. Under the CPL parametrization, the Quintom-B evolution favored by current observations indicates that dark energy gradually weakens, and the Universe is expected to return to a decelerated expansion phase if this parametrization is extrapolated into the future. However, the current observational constraints do not uniquely determine the future evolution of dark energy, and other possible cosmic fates may arise from different dynamical behaviors of dark energy.

In this paper, we investigate the future evolution of the Quintom cosmology in light of current DESI observational results.
In Sec.~\ref{sec:future}, we give a more general discussion on possible future expansion histories associated with different dynamical dark energy models. In
Sec.~\ref{sec:oscillating}, we consider a two-field oscillating Quintom model and investigate its predictions for the future evolution of the Universe satisfying current observational constraints.

\section{Dynamical Dark Energy and the Future Fate of the Universe}
\label{sec:future}

The EoS parameter of dark energy $w_{\mathrm{de}}$ plays a significant role
in determining the future evolution of the Universe. Depending on the range of values taken by $w_{\mathrm{de}}$ during the future evolution, different cosmic expansion behaviors can arise. In particular, when dark energy dominates the cosmic energy, 
the possible expansion behaviors can be schematically classified as
\begin{equation}
\begin{aligned}
w_{\mathrm{de}}<-1
&\quad\Longrightarrow\quad \text{Big Rip},\\
w_{\mathrm{de}}=-1
&\quad\Longrightarrow\quad \text{de Sitter expansion},\\
-1<w_{\mathrm{de}}<-\frac{1}{3}
&\quad\Longrightarrow\quad
\text{eternal accelerated expansion},\\
w_{\mathrm{de}}=-\frac{1}{3}
&\quad\Longrightarrow\quad \text{linear expansion},\\
w_{\mathrm{de}}>-\frac{1}{3}
&\quad\Longrightarrow\quad \text{decelerated expansion}.
\end{aligned}
\label{eq:future_classification}
\end{equation}

During the accelerated expansion phase, the deceleration parameter can be used to characterize accelerated expansion (q<0) and decelerated expansion (q>0).
\begin{align}
    q \equiv-\frac{a\ddot a}{\dot a^{2}}
        =   -1-\frac{\dot H}{H^2},
\qquad H\equiv \frac{\dot a}{a}.
\end{align}

In particular, a phantom EoS with $w_{\mathrm{de}}<-1$ and 
positive energy density generally produces a Big Rip in finite proper time 
in standard general relativity. These statements assume $w_{\mathrm{de}}$ 
remains within a given range and a dark energy dominated future. 
The future fate of the Universe can be much richer when the EoS evolves across these different regimes, additional cosmic components 
are included, or the underlying gravitational dynamics are modified.

For the CPL parametrization the EoS parameter $w$ involves linearly with the scale factor:
\begin{equation}
w_{\mathrm{CPL}}(a)=w_0+w_a(1-a),
\label{eq:CPL}
\end{equation}
where $w_0$ and $w_a$ characterize the present EoS and its scale-factor dependence.
The corresponding dark energy density evolves as
\begin{equation}
\rho_{\mathrm{de}}(a)=
\rho_{\mathrm{de},0}
a^{-3(1+w_0+w_a)}
e^{3w_a(a-1)}.
\label{eq:CPL_density}
\end{equation}

The far-future behavior of this expression depends strongly on the sign of $w_a$. For $w_a>0$, the exponential factor grows without bound as $a\rightarrow\infty$, so the dark energy density diverges. In a spatially flat Universe containing pressureless matter and this dark energy component, with standard general relativistic Friedmann dynamics and positive dark energy density, the asymptotic expansion is phantom like and reaches a Big Rip in finite proper time.

For $w_a<0$, the exponential factor instead drives $\rho_{\mathrm{de}}$ to zero as $a\rightarrow\infty$. Since pressureless matter scales as $\rho_m\propto a^{-3}$, it eventually dominates over the exponentially decreasing dark energy density in this minimal setting. The resulting asymptotic expansion is matter dominated and decelerated.

\begin{figure}[htbp]
    \centering
    \includegraphics[width=\textwidth]{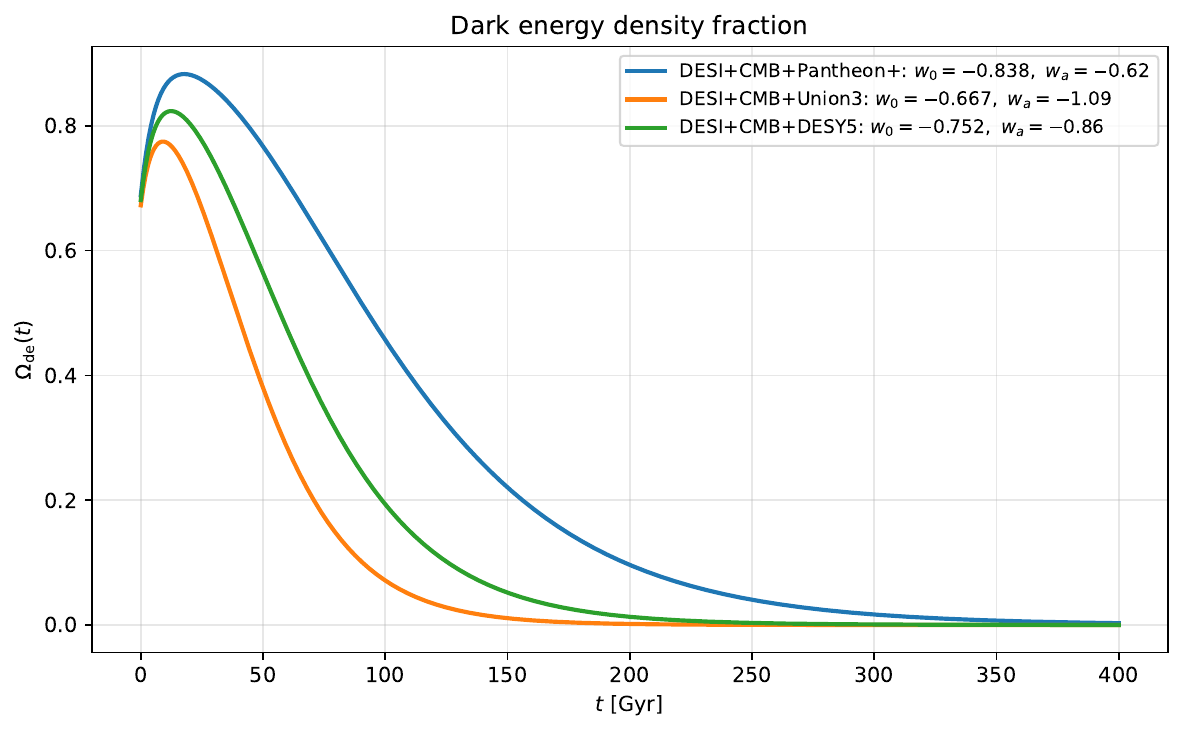}
    \caption{Future evolution of the dark energy density parameter $\Omega_{\mathrm{de}}$ under the CPL parametrization constrained by DESI data.}
    \label{fig:OmegaDE_CPL}
\end{figure}

\begin{figure}[htbp]
    \centering
    \includegraphics[width=\textwidth]{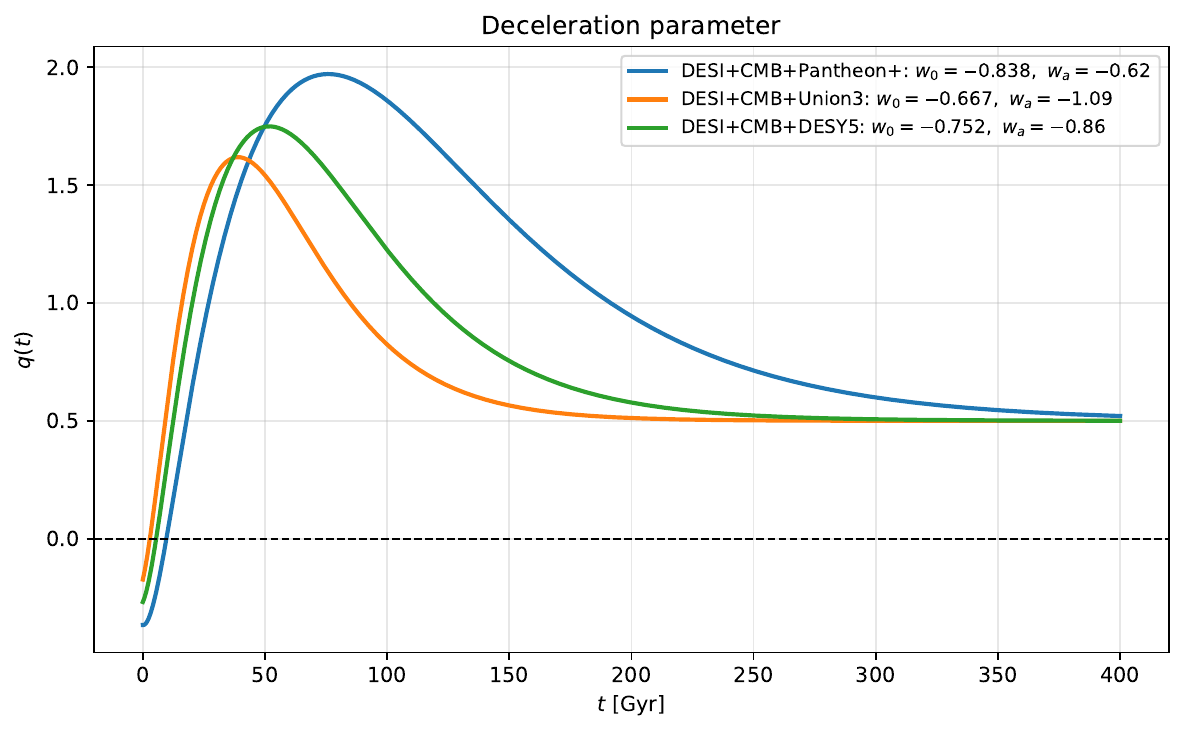}
    \caption{Future evolution of the deceleration parameter $q(t)$ under the CPL parametrization constrained by DESI data.}
    \label{fig:q_CPL}
\end{figure}

Recent DESI DR2 analyses combined with supernova and cosmic microwave background data have explored CPL parameter regions exhibiting Quintom-B like behavior. The best-fit CPL parameters obtained from the DESI DR2 analyses are~\cite{DESI:2025zgx}: DESI+CMB+Pantheon+ gives $w_0=-0.838$ and $w_a=-0.620$; DESI+CMB+Union3 gives $w_0=-0.667$ and $w_a=-1.090$; and DESI+CMB+DESY5 gives $w_0=-0.752$ and $w_a=-0.860$. The corresponding evolutions of the dark energy density parameter $\Omega_{\mathrm{de}} \equiv \rho_{\mathrm{de}}/{\rho_{\mathrm{crit}}}$ and the deceleration parameter $q$ are shown in Fig.~\ref{fig:OmegaDE_CPL} and Fig.~\ref{fig:q_CPL}.

For the $w_0 w_a$CDM model under DESI constraints, the Universe returns to a matter-dominated phase after a period of dark energy domination. The accelerated expansion then transits to decelerated expansion as dark energy weakens. Eventually, the deceleration parameter approaches 0.5, the value expected for a matter dominated Universe.

For parameter choices with $w_a<0$, the CPL extrapolation can therefore lead to a future transition away from dark energy domination. 

This conclusion, however, is conditional on the parametrization and its extrapolation well beyond the epoch directly constrained by observations. The CPL form is a phenomenological description designed to characterize dark energy evolution over a finite cosmological interval. Its linear dependence on the scale factor may not necessarily represent the far-future behavior of a fundamental theory. In particular, the EoS may cross $-1$ repeatedly, rather than undergo a single transition between quintessence and phantom regimes. In fact, the non-parametric reconstructing  dark energy EoS indeed support the possibility of such behavior~\cite{Zhao:2017cud,Wang:2018fng,DESI:2025wyn,Escamilla:2024fzq,Wang:2025xvi,Goldstein:2025epp,Hussain:2026wss}. This possibility opens up a broader range of potential future expansion histories and cosmic fates.

\section{Oscillating Quintom Model}
\label{sec:oscillating}

An oscillating Quintom model provides a framework in which the effective
dark energy EoS can cross $w_{\mathrm{de}}=-1$ repeatedly. A simple
realization uses two scalar fields, one with a canonical kinetic term
and the other with a phantom kinetic term. For metric signature
$(+,-,-,-)$, consider the action
\begin{equation}
S=\int \mathrm{d}^4x\,\sqrt{-g}\,
\left[
\frac{1}{2}\partial_\mu\phi\,\partial^\mu\phi
-\frac{1}{2}\partial_\mu\psi\,\partial^\mu\psi
-V(\phi,\psi)
\right].
\label{eq:quintom_action}
\end{equation}
Here $\phi$ denotes the canonical scalar field and $\psi$ the phantom
field.

In a homogeneous and isotropic Friedmann--Robertson--Walker (FRW)
spacetime, the energy density and pressure of the two-field system are
\begin{align}
\rho_{\mathrm{de}}
=\frac{1}{2}\dot{\phi}^{\,2}
-\frac{1}{2}\dot{\psi}^{\,2}
+V(\phi,\psi),
\label{eq:quintom_density}\; \;
p_{\mathrm{de}}
=\frac{1}{2}\dot{\phi}^{\,2}
-\frac{1}{2}\dot{\psi}^{\,2}
-V(\phi,\psi).
\end{align}
The corresponding field equations are
\begin{align}
\ddot{\phi}+3H\dot{\phi}
+\frac{\partial V}{\partial\phi}=0,
\label{eq:phi_eom}\; \;
\ddot{\psi}+3H\dot{\psi}
-\frac{\partial V}{\partial\psi}=0,
\end{align}
where $H=\dot{a}/a$ is the Hubble parameter. The opposite signs of the
kinetic contributions allow $\rho_{\mathrm{de}}+p_{\mathrm{de}}$ to
change sign. Provided that $\rho_{\mathrm{de}}$ remains nonzero, this
can generate crossings of the effective EoS through $w_{\mathrm{de}}=-1$.

In Ref.~\cite{Xiong:2008ic}, a specific form of the potential was adopted:
\begin{equation}
V(\phi,\psi)=
\left(\Lambda_0+\lambda\phi\psi\right)^2
+\frac{1}{2}m^2\phi^2
-\frac{1}{2}m^2\psi^2,
\label{eq:quintom_potential}
\end{equation}
where $\lambda$ is a dimensionless coupling and $\Lambda_0$ has
dimensions of mass squared. The parameter $m$ sets the characteristic
field oscillation scale. For suitable parameter choices, this potential
has been used to construct periodic field configurations in a
scalar field dominated cosmological background.

Motivated by such solutions, we consider the oscillatory field ansatz
\begin{align}
\phi(t)&=\sqrt{A_0}\cos(mt+\delta),
\label{eq:phi_osc}\; \;
\psi(t)=\sqrt{A_0}\sin(mt+\delta),
\end{align}
where $A_0$ sets the squared field amplitude and $\delta$ is a phase parameter. The phase specifies the initial position along the oscillatory trajectory. For convenience, we set \(\Lambda_0=0\) and define $ \theta\equiv mt+\delta$. The self-consistency condition from the second Friedmann equation also requires $\lambda=\frac{\sqrt{3}m}{2M_p}$.

In the analytical solution with dark energy as the only component, the energy density and pressure of the two-field quintom model can be expressed in the following periodic forms:

\begin{align}
\rho_{\mathrm{de}}
&=\frac{3A_0^2m^2}{16M_p^2}\sin^2(2\theta).\label{eq:rho_de} \\
p_{\mathrm{de}}
&=-A_0m^2\cos(2\theta)-\frac{3A_0^2m^2}{16M_p^2}\sin^2(2\theta).
\end{align}

The corresponding dark energy EoS parameter can be expressed as
\begin{equation}
w_{\mathrm{de}}(\theta)=-1-\frac{16M_p^2}{3A_0}
\frac{\cos(2\theta)}{\sin^2(2\theta)}.
\end{equation}

To connect this model to the real Universe and explore possible future evolutionary scenarios, we include the matter components. Although the analytical solution no longer holds strictly once matter is included, we can assume that the dark energy component satisfies the above relation and approximately retains the properties of the original two-field model at the present epoch.

\begin{align}
3 M_{\mathrm{p}}^2 H^2 & =\rho_m+\rho_{\mathrm{de}}, \\
-2 M_{\mathrm{p}}^2 \dot{H} & =\rho_m+\rho_{\mathrm{de}}+p_{\mathrm{de}},
\end{align}

A linear expansion of the dark energy EoS parameter around the present epoch gives the approximate CPL parametrization. In this sense, the CPL parametrization can be regarded as a local linear expansion of the exact EoS about the present epoch.

\begin{equation}
w_{\mathrm{de}}\simeq w_{\rm CPL}(a)=w_0+w_a(1-a).
\end{equation}
At the present epoch, $a=1$, and hence
\begin{equation}
w_0=w(a=1).
\end{equation}
Introducing
\begin{equation}
X_0\equiv\cos(2\theta_0),
\end{equation}
where we denote the present value of the phase by $\theta_0\equiv\theta(t_0)$. We obtain
\begin{equation}
w_0
=
-1
-\frac{16M_p^2}{3A_0}
\frac{X_0}{1-X_0^2}
\label{eq:w0}
\end{equation}

To obtain the corresponding CPL parameter $w_a$, we expand the exact EoS around $a=1$, which gives
\begin{equation}
w_a
=-\left.\frac{dw}{da}\right|_{a=1}=-\frac{32M_p^2m}{3A_0H_0}
\frac{1+X_0^2}{\sin^3(2\theta_0)}.
\label{eq:wa}
\end{equation}

This provides an approximate mapping between the CPL parameters and the theoretical parameters. Using the observationally constrained CPL parameters, we can approximately determine the corresponding $A_0$ and $X_0$ parameters. Furthermore, the corresponding value of $m$ can also be obtained from the value of the dark energy density parameter and Eq.~\eqref{eq:rho_de}.

\begin{equation}
m=\frac{4M_p^2H_0\sqrt{\Omega_{\mathrm{DE},0}}}
{A_0|\sin(2\theta_0)|}.
\end{equation}

For an expanding Universe, substituting this relation into Eq.~\eqref{eq:wa}, we could obtain

\begin{equation}
w_a=
-\frac{128M_p^4\sqrt{\Omega_{\mathrm{DE},0}}}
{3A_0^2}
\frac{1+X_0^2}{(1-X_0^2)^2}.
\end{equation}

It is worth noting that in this specific physical model, the dark energy EoS parameter is typically a derived quantity, while the energy density and pressure are determined by the properties of the fields or gravity theories. Although the EoS parameter and the continuity equation involving $w_{\mathrm{de}}$ can provide equivalent descriptions of the evolution of the dark energy component, a difficulty arises at certain special points. In particular, $w_{\mathrm{de}}$ diverges when the energy density vanishes, which leads to numerical difficulties when solving the evolution equations in terms of $w_{\mathrm{de}}$. However, this divergence does not indicate any physical singularity in the energy density, in the pressure or in the continuity equation itself. This simply shows that the EoS relation $p=w\rho$ is not always an appropriate way to describe the physics of a specific model.

Moreover, at $\rho_{\mathrm{de}}=0$,  the EoS parameter becomes ill-defined, even though the pressure remains regular. Consequently, directly evaluating the continuity equation in terms of $w_{\mathrm{de}}$ can become numerically problematic at these points. In fact, the pressure remains regular, and the energy density can continue to evolve smoothly according to the continuity equation written in terms of the pressure. Therefore, instead of using $\dot{\rho}_{\mathrm{de}}=-3H(1+w_{\mathrm{de}})\rho_{\mathrm{de}}$, one can directly employ $\dot{\rho}_{\mathrm{de}}=-3H(\rho_{\mathrm{de}}+p_{\mathrm{de}})$ thereby avoiding the numerical difficulties associated with the divergence of $w_{\mathrm{de}}$.

By substituting these parameters and the present boundary conditions into the cosmological equations, and retaining the original analytical expression for the dark energy pressure, we can numerically investigate the future fate of the Universe in this model.

\begin{figure}[htbp]
  \centering
  \includegraphics[width=\textwidth]{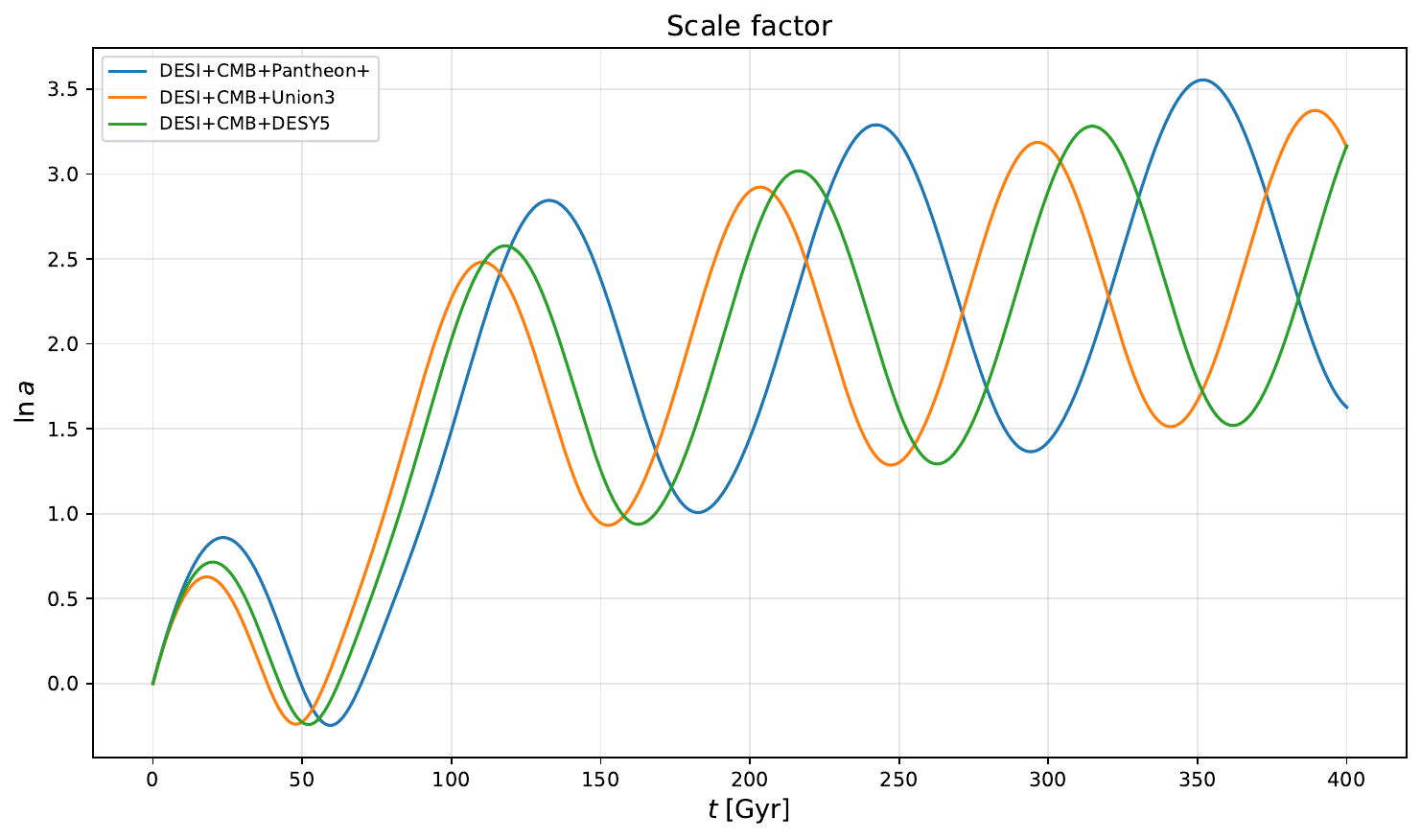}
  \caption{Future evolution of the scale factor $\ln a(t)$ in the oscillating Quintom model. Turning points correspond to the moments where the Hubble parameter $H(t)$ crosses zero.}
  \label{fig:a_OQ}
\end{figure}

Fig.~\ref{fig:a_OQ} shows $\ln a$ as a function of cosmic time $t$.
Unlike the monotonic growth in $\Lambda$CDM, the scale factor for oscillating Quintom dark energy exhibits decreasing phases associated with cosmic contraction. The scale factor evolves through alternating phases of expansion and contraction, while exhibiting an overall increasing trend.

\begin{figure}[htbp]
  \centering
  \includegraphics[width=\textwidth]{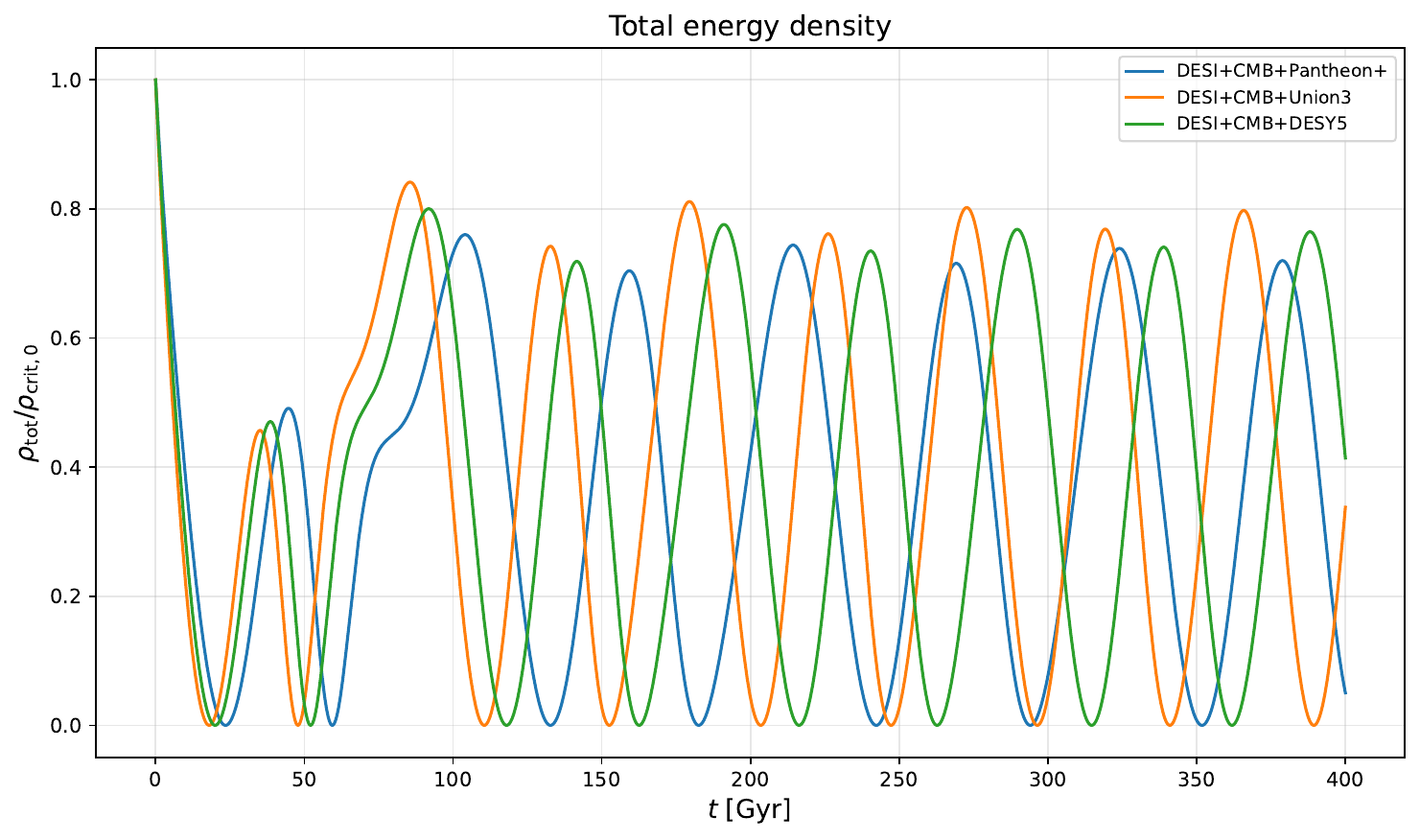}
  \caption{Future evolution of the normalized total density $\rho_{\mathrm{tot}}(t)/\rho_{\mathrm{crit},0}$.
The total energy density periodically approaches zero at the turning points between cosmic expansion and contraction.}
  \label{fig:Otot_OQ}
\end{figure}

Fig.~\ref{fig:Otot_OQ} shows the evolution of the total energy density of the Universe. The total energy density can periodically approach zero, corresponding to transitions between cosmic expansion and contraction. Its oscillatory dynamics also lead to a cyclic scenario of cosmic expansion and contraction.  In this model, both the dark energy density and the total energy density can approach zero. Consequently, the dimensionless density parameter and EoS parameters would diverge when the corresponding energy density approaches zero. Therefore, EoS parameters and $\Omega_{\mathrm{de}}$ are not always suitable quantities for describing the evolution of the dark energy and the Universe in this scenario.

\begin{figure}[htbp]
  \centering
  \includegraphics[width=\textwidth]{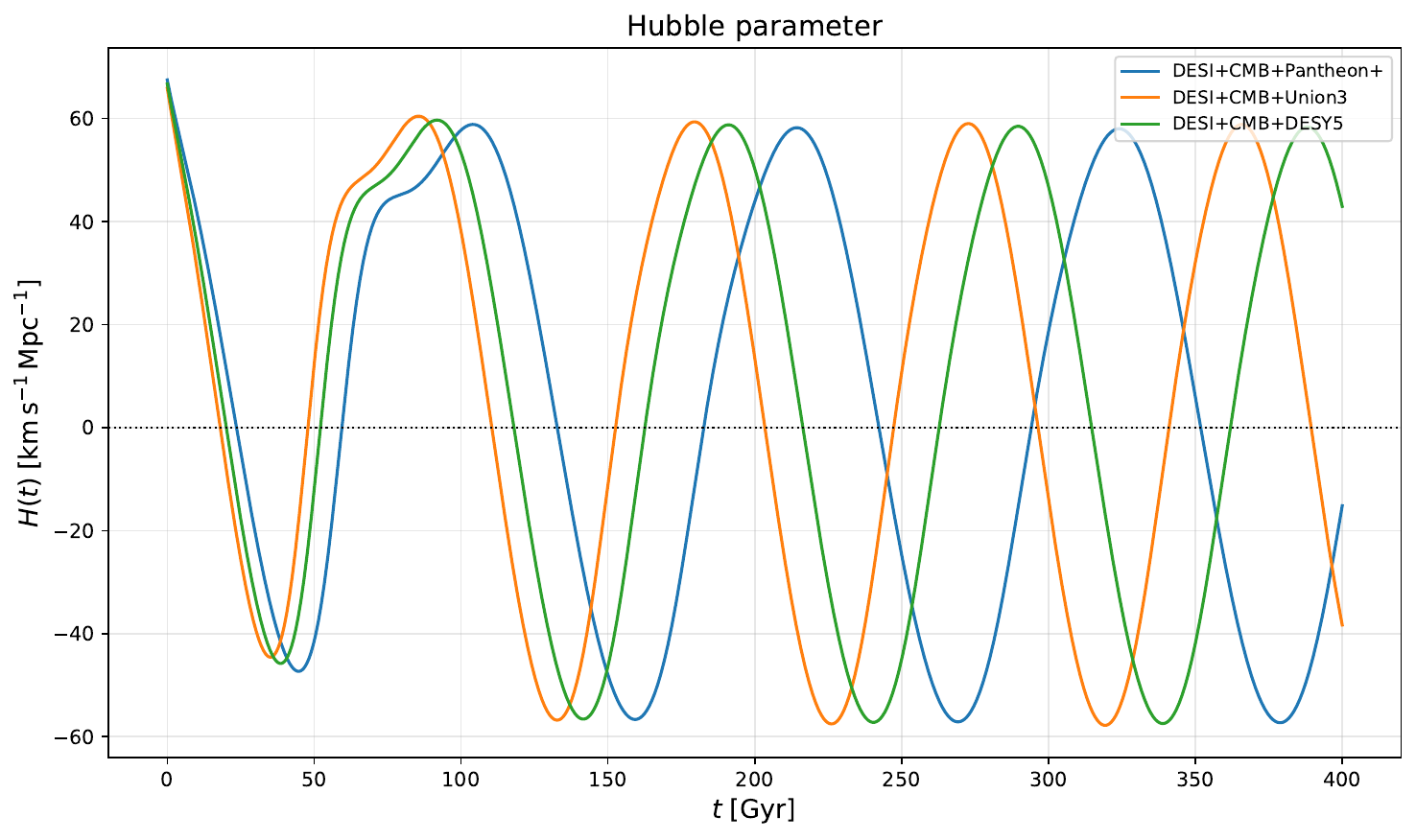}
  \caption{Future evolution of the Hubble parameter $H(t)$ in the oscillating Quintom model. The black dashed line is $H=0$.}
  \label{fig:H_OQ}
\end{figure}

The evolution of the Hubble parameter provides important information about the oscillatory behavior of the Universe.
As shown in Fig.~\ref{fig:H_OQ}, the turning points between these phases are characterized by the vanishing of the Hubble parameter, indicating transitions between expansion and contraction. The sign of $H$ can also distinguish between the two phases: $H>0$ describes expansion, and $H<0$ describes contraction.

\begin{figure}[htbp]
  \centering
  \includegraphics[width=\textwidth]{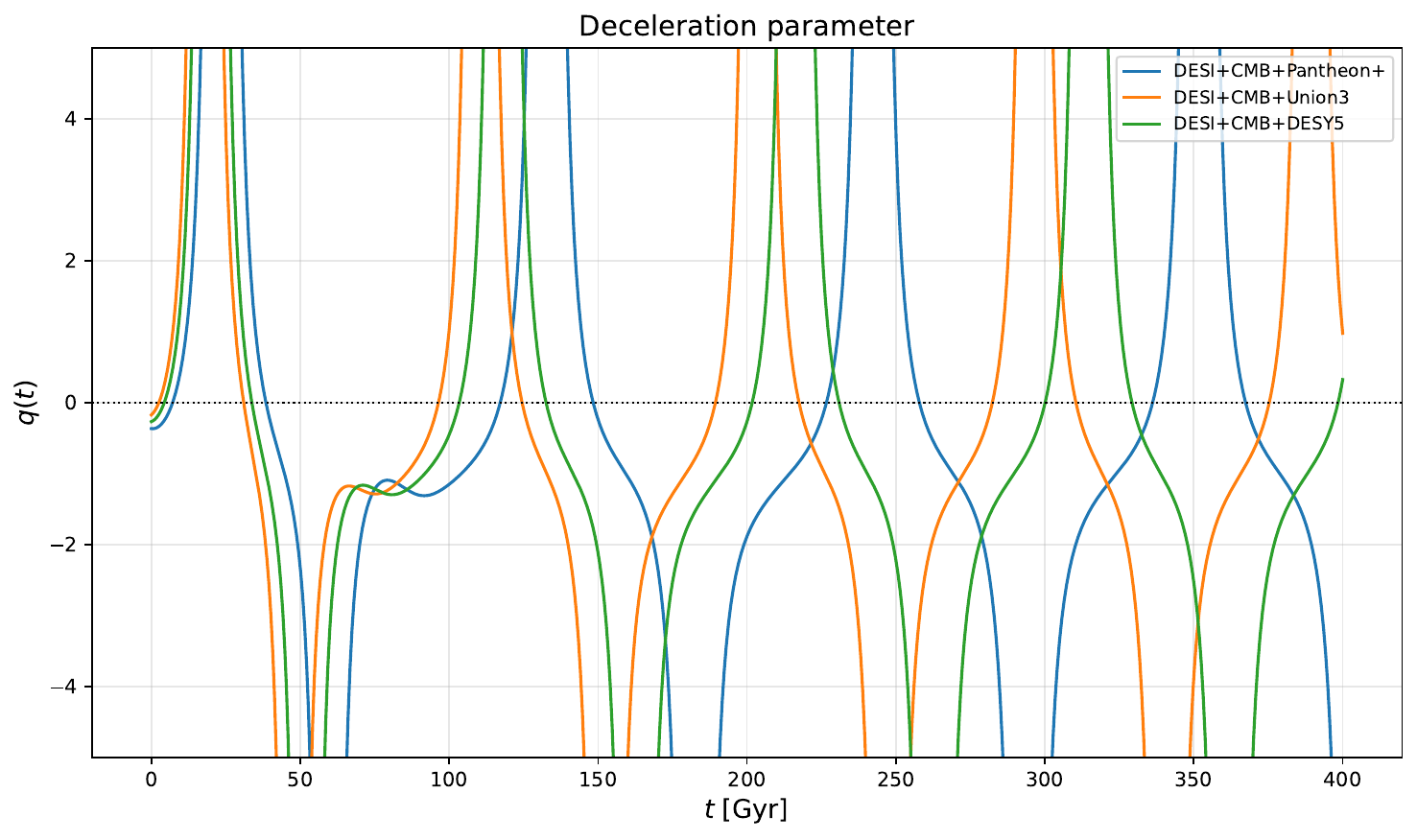}
  \caption{Future evolution of the deceleration parameter $q(t)$. In the expanding phase, $q>0$ and $q<0$ means deceleration and acceleration; in the contracting phase the interpretation is reversed, $q>0$ means accelerated contraction and $q<0$ means decelerated contraction.}
  \label{fig:q_OQ}
\end{figure}

Finally, Fig.~\ref{fig:q_OQ} presents the evolution of the deceleration parameter. The evolution of the deceleration parameter \(q\) should be considered together with that of the Hubble parameter \(H\), since its physical interpretation depends on whether the Universe is expanding or contracting. Therefore, the two quantities together provide a more complete picture of the oscillatory cosmic dynamics.

During expansion, $q<0$ corresponds to accelerated expansion, while $q>0$ indicates decelerated expansion. During contraction, the physical interpretation is reversed: $q>0$ describes accelerated contraction, whereas $q<0$ corresponds to decelerated contraction. These different behaviors are summarized in Table~\ref{tab:q}.

\begin{table}[htbp]
  \centering
  \begin{tabular}{lcc}
    \hline
    Phase & $q>0$ & $q<0$ \\
    \hline
    Expanding ($H>0$)   & decelerated expansion & accelerated expansion \\
    Contracting ($H<0$) & accelerated contraction & decelerated contraction \\
    \hline
  \end{tabular}
  \caption{Physical interpretation of the sign of the deceleration
           parameter $q(t)$ in the expanding and
           contracting phases.}
  \label{tab:q}
\end{table}

These results demonstrate that the oscillating Quintom scenario can produce a future cosmological evolution involving alternating expansion and contraction, which differs significantly from the future evolution predicted by extrapolating the CPL parametrization.  This shows that the present observational constraints on dark energy do not uniquely determine the future fate of the Universe. The ultimate cosmic evolution can depend crucially on the underlying theoretical description of dark energy.

\section{Conclusion}

In this work, we have investigated the possible future fates of the Universe in Quintom dark energy scenarios.
We examined the future evolution of the Universe under the CPL parametrization using the best-fit parameters from the DESI DR2 results. For the CPL parameter with $w_a<0$ favored by DESI, the dark energy density fraction gradually decreases and the Universe eventually returns to a matter-dominated, decelerated expansion phase. This result illustrates that the Quintom-B like behavior favored by current observational constraints does not necessarily lead to eternal accelerated expansion. 

We then investigated a two-field oscillating Quintom model whose effective dark energy EoS repeatedly crosses $-1$. By matching the model parameters to the observationally constrained CPL parameters, we established a connection between the oscillating Quintom framework and current cosmological observations. We further extended the analysis to a universe containing matter component. Since the original analytical solution is no longer exact in the presence of matter, we retained the analytical pressure expression of the dark energy dominated solution and numerically solved the corresponding background equations.

We showed that the divergence of $w_{\mathrm{de}}$ does not necessarily correspond to a physical singularity when energy density of dark energy vanishes. The energy density and pressure could remain regular. This oscillating Quintom model shows a different future evolution from that predicted by the CPL parametrization. The oscillatory behavior of the dark energy dynamics drives alternating phases of cosmic expansion and contraction, suggesting a possible cyclic cosmological scenario. These results demonstrate the rich possibilities of the Quintom dark energy theory in the future evolution of the universe.

\section*{Acknowledgments}
We thank Taotao Qiu for useful discussions and comments on the manuscript.
This work was supported in part by the National Key R$\&$D Program of China Grant (2024YFC2207500), by the National Natural Science Foundation of China (92476203, 12247101, W2611007, 12433002), by CAS young
interdisciplinary  innovation team (JCTD-2022-20), by the Fundamental Research Funds for the Central Universities (Grant No. lzujbky-2025-jdzx07), by the Natural Science Foundation of Gansu Province (No.25JRRA799), by the ‘111 Center’ under Grant No.(B20063, B23042),  by ``Talent Scientific Fund of Lanzhou University'' and CSC Innovation Talent Funds. XR thanks the support from the activity ``APCTP-2026-F02''. The authors used AI-assisted tools to assist in checking consistency and improving the language of the manuscript. The authors take full responsibility for the published content. 

\bibliographystyle{JHEP}
\bibliography{refer}

\end{document}